\documentclass[conference,letterpaper]{IEEEtran}
\IEEEoverridecommandlockouts
\usepackage{cite}
\usepackage{amsmath,amssymb}
\usepackage{graphicx}
\usepackage{afterpage}
\usepackage{booktabs}
\usepackage{url}
\usepackage[T1]{fontenc}
\newcommand{\NeuralDescription}{it has three 32-channel convolutions (kernel five; dilations 1, 4, 16), last/mean pooling, a 32-unit hidden head, and 12,897 parameters. Adaptive moment estimation (Adam) uses learning rate $10^{-3}$, batch size 2,048, and 12 epochs with training-frequency-weighted binary cross-entropy. Validation AP selects the checkpoint. Graphics processing unit seeds are fixed; nondeterministic convolution kernels are enabled.}

\title{Smart-Meter Anomaly Detection Under Domain Shift: Ranking Quality Versus Alarm Burden}
\author{\IEEEauthorblockN{Fahimeh Orvati Nia}
\IEEEauthorblockA{Texas A\&M University\\fahimehorvatinia@tamu.edu}}
\begin{document}
\bstctlcite{IEEEauthornames}
% Exact all-other-authors notice currently published by TPEC 2027.
\IEEEpubid{\makebox[\columnwidth][l]{\raisebox{-20pt}[0pt][0pt]{979-8-3315-5720-1/26/\$31.00~\copyright~2027 IEEE}}\hspace{\columnsep}\makebox[\columnwidth]{}}
\maketitle
\begin{abstract}
Smart-meter anomaly screening is useful only when better score rankings translate into a manageable alarm burden on unseen assets. We test whether compact historical-neighborhood similarities and trailing Haar contrasts improve causal (past-only) current-hour screening under building, calendar, and measurement-domain shifts. The study holds the learner, training examples, and threshold rules fixed across feature ablations. It uses 191 commercial-building meters and a separately trained evaluation on 54 appliance channels in six homes with manual annotations. On the commercial-building data, combined features raise mean average precision from 0.6071 to 0.6301 (3.8 percent), while the harmonic mean of precision and recall (F1 score), averaged across partitions, changes only from 0.6271 to 0.6275. At thresholds transferred from validation-normal scores, recall rises from 0.5599 to 0.6067, but false-positive readings increase from 0.1163 to 0.1681 per meter-day. On the independent appliance data, mean average precision rises from 0.0279 to 0.0337 across four homes containing test anomalies, with gains in only two; an Isolation Forest reaches 0.0418. Equal-review-budget and target-history diagnostics expose further reversals. Ranking quality, threshold calibration, and alarm burden must therefore be evaluated separately under shift. To support reproducibility, a permanent, versioned release of the code, configurations, and evaluation scripts will be made publicly available upon acceptance.
\end{abstract}

% Queue the full-width overview early so it appears on page 2.
\begin{figure*}[t]
\centering
\includegraphics[width=\textwidth]{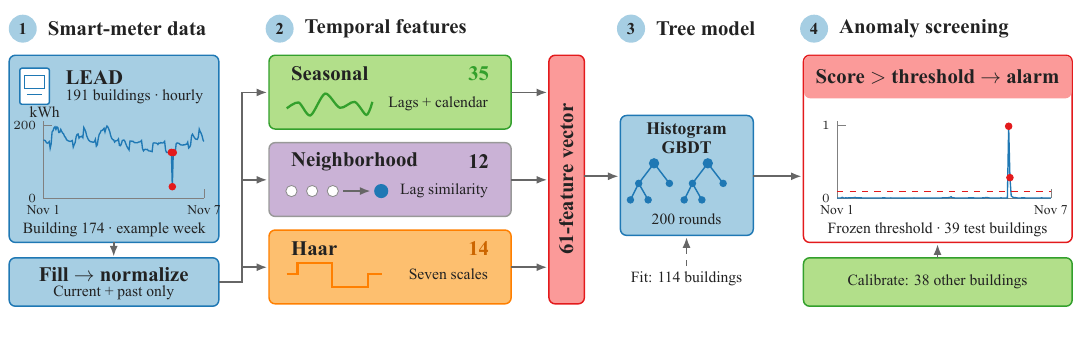}
\caption{Visual overview. Gradient-boosted decision trees (GBDT); kilowatt-hours (kWh). Branch icons are schematic; traces show actual LEAD readings and saved scores for building 174, November 1--7, 2016. Red dots mark annotated readings (input) and threshold exceedances (output). This interval illustrates the workflow, not aggregate performance.}
\label{fig:architecture}
\end{figure*}

\section{Introduction}
Anomaly screening helps utilities and building operators direct limited attention toward unusual advanced metering infrastructure (AMI) records, including metering problems, abnormal equipment behavior, and unexpected operating schedules, before a complete diagnosis is available~\cite{gulati2022lead,nia2026ganlstm,chong2025wavelet}. The decision is operational: a useful detector must rank informative records highly while keeping the investigation workload manageable after it moves to buildings with different scales, schedules, or load compositions. Published detectors differ in information sets, prediction units, and validation protocols (Section~\ref{sec:related}), so their reported scores do not settle this question.

Anomaly ranking, threshold calibration, and alarm burden (review workload) answer different questions. Average precision (AP) evaluates score ordering, whereas an alarm rule commits to one operating point whose false-positive rate (FPR) can drift under shift. Better ranking may therefore yield no gain in the harmonic mean of precision and recall (F1 score), or recover more anomalies only by increasing review workload.

We therefore ask three questions. Do compact temporal summaries improve ranking beyond a seasonal tree baseline and a dense-lag control when all alternatives use the same causal, past-only information? Do any gains remain at thresholds selected only on validation data and at equal review budgets? Do the findings replicate on independently measured and annotated appliance loads? These questions concern representation and decision transfer, not a new transform or a universally superior detector.

Our detector appends two past-only feature groups to a 35-feature seasonal baseline (B): 12 neighborhood features (N) and 14 trailing Haar features (W), giving 61 inputs to a fixed histogram-based gradient boosting (HGB) classifier. The Large-scale Energy Anomaly Detection (LEAD) data set supplies 191 commercial buildings~\cite{gulati2022lead}, and the Personalised Retrofit Decision Support Tools for United Kingdom Homes using Smart Home Technology (REFIT) project supplies 54 appliance channels in six homes~\cite{rashid2019refit,murrayrefitclean,rashidrefitannotations}.

The study contributes a reproducible causal protocol that combines building, calendar, and independent measurement-domain evaluation without future readings; a quantified ranking--workload divergence, in which combined features raise mean LEAD AP from 0.6071 to 0.6301 but leave mean F1 essentially unchanged and increase false-positive readings at the validation-normal threshold; and REFIT and equal-budget analyses that identify where the apparent benefit transfers and where it reverses.

\IEEEpubidadjcol
\section{Related Work}\label{sec:related}
\subsection{Energy anomaly detection}
LEAD annotates hourly commercial-building meter series drawn from the Building Data Genome Project 2 (BDG2) data~\cite{gulati2022lead,miller2020bdg2}; annotators flagged visually unusual profiles rather than confirmed faults, and we use the public labeled small release. The winning competition solution~\cite{fu2022trees} pairs difference and ratio features over daily and weekly lags with building-disjoint validation and boosted trees, but admits future shifts, so our past-only adaptation is not an exact reproduction; later LEAD work adds exogenous and value-change features under tree and neural ensembles~\cite{buaprakhong2026features}. Reconstruction detectors include a generative adversarial network (GAN) with soft dynamic-time-warping inversion~\cite{prabhu2024energygan} and our GAN with long short-term memory (LSTM) study, which classifies 60-hour windows~\cite{nia2026ganlstm}. Wavelet--LSTM models target event-induced campus anomalies~\cite{chong2025wavelet}; LSTM transfer with similarity-based source selection~\cite{shahid2025transfer} and factorized sequential networks~\cite{moghaddass2026factorized} address heterogeneous portfolios. At the appliance level, Rashid et al.~\cite{rashid2019refit} evaluate disaggregated REFIT loads against manual annotations~\cite{murrayrefitclean,rashidrefitannotations}. Their information sets, prediction units, and validation protocols differ, so reported scores are not comparable, and none isolates compact past-only descriptors for current-hour decisions under building and calendar shift.

\subsection{Representations and evaluation}
Neighborhood aggregation in anomaly detection usually relates synchronized variables, as in graph deviation networks~\cite{deng2021gdn} and graph attention over building energy variables~\cite{zhang2023graphenergy}. We score one meter at a time, so the neighborhood is temporal: standardized comparisons between the current reading and its own history. Similarity-weighted pooling is motivated by neighborhood feature pooling (NFP) for remote-sensing classification~\cite{nia2026nfp}; the learned spatial layer is not transferred, and the descriptors express agreement with history, not electrical connectivity. Causal wavelet residuals already serve industrial sensor detection~\cite{teng2026causalwavelet}, and wavelet objectives regularize sparse-view 3-D reconstruction~\cite{salehi2026lgdwt}, so we claim no transform-level novelty. The traceable extraction-to-analysis workflow follows our plant-phenotyping pipeline~\cite{nia2026plant}.

Point adjustment inflates apparent scores, even for random detectors~\cite{kim2022rigorous}, and a single metric conceals operational preferences~\cite{sorbo2024metrics}, so we report point predictions, segment hits, and workload separately. Held-out sites remain open in the LEAD literature~\cite{fu2022trees}, and BDG2 shares ancestry with LEAD~\cite{miller2020bdg2}, so REFIT supplies the independent domain. Unlike the surveyed detectors, we fix the learner, training examples, and threshold rules and vary only the representation.

\section{Method}
\subsection{Information set and preprocessing}
Fig.~\ref{fig:architecture} summarizes the flow. Let $r_{b,t}\geq0$ be consumption and $y_{b,t}\in\{0,1\}$ its annotation. The current reading is scored without future inputs. An unlabeled 28-day enrollment period $E$ defines a median and interquartile range (IQR):
\begin{equation}
 \begin{aligned}
 m_b&=\operatorname{median}_{t\in E}\log(1+r_{b,t}),\\
 q_b&=\max\{\operatorname{IQR}_{t\in E}\log(1+r_{b,t}),0.1\}.
\end{aligned}
\end{equation}
Only observed enrollment readings enter these statistics. Thereafter $x_{b,t}=[\log(1+\tilde r_{b,t})-m_b]/q_b$. History is forward-filled for at most 24 hours; longer gaps use $\exp(m_b)-1$. Missing current readings are unscored, and enrollment is excluded from fitting and evaluation. Target enrollment is therefore an adaptation assumption, not zero-shot deployment.

After hourly reindexing, the 35-feature baseline contains the current value; lags $\{1,2,3,6,12,24,48,168\}$; absolute and stabilized relative changes; past-only 24/168-hour means, deviations, and missing fractions; and cyclic hour/weekday encodings. Relative changes use denominator $|r_{b,t-k}|+\max\{\exp(m_b)-1,1\}$. No building identifier is included.

\subsection{Seasonal neighborhood descriptors}
\begin{figure*}[t]
\centering
\includegraphics[width=\textwidth]{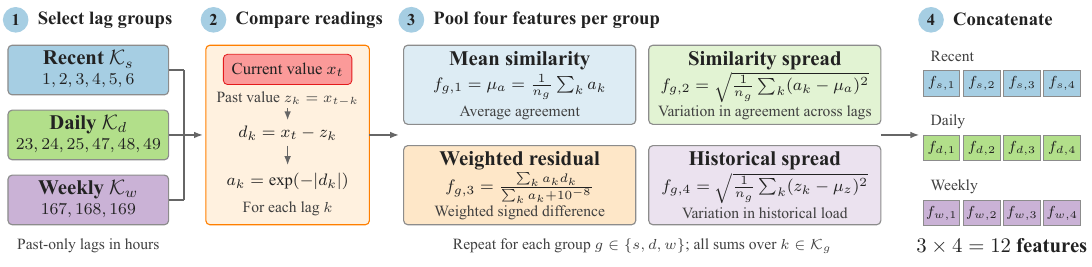}
\caption{Detailed neighborhood computation within Fig.~\ref{fig:architecture}. Group sizes $n_g=|\mathcal K_g|$ are 6, 6, and 3; $\mu_z=n_g^{-1}\sum_{k\in\mathcal K_g}z_k$. Time $t$ is suppressed in pooled quantities. Step 3 uses population standard deviations and a $10^{-8}$ residual stabilizer; step 4 concatenates the three four-feature vectors. Colored cells indicate grouping, not measured values.}
\label{fig:neighborhood}
\end{figure*}

Fig.~\ref{fig:neighborhood} details the recent, daily, and weekly lag groups $\mathcal K_s$, $\mathcal K_d$, and $\mathcal K_w$. Each compares standardized $x_t$ with historical $x_{t-k}$; the building subscript is suppressed. Exponential similarity has bandwidth one standardized unit. Four reductions per group yield 12 descriptors of agreement and variation, not electrical connectivity. Similarity weighting can downweight strong changes; the ablations test its benefit.

\subsection{Trailing multiscale contrasts}
For widths $m\in\{2,4,8,16,32,64,128\}$, form a trailing Haar detail coefficient
\begin{equation}
 w_{t,m}=\frac{1}{\sqrt m}\left[
 \sum_{j=0}^{m/2-1}x_{t-j}-
 \sum_{j=m/2}^{m-1}x_{t-j}\right].
\end{equation}
We retain $w_{t,m}$ and $|w_{t,m}|$, giving 14 features. These trailing, overlapping contrasts are not a decimated full-series discrete wavelet transform. Both Haar ablations use the same signed and absolute coefficients.

Concatenating the three groups gives 61 features. A histogram-gradient-boosted classifier produces the anomaly score; shared settings across B and its component ablations isolate representation effects.

\subsection{Decision rules}
Two thresholds are selected on validation data and then frozen. The first maximizes validation F1; its test F1, precision and recall assess a conventional operating point. The second is the empirical 99th percentile of scores for validation-normal readings, using the higher order statistic and a strict $s>\tau$ decision. Ties can make validation FPR smaller than 1\%. This is an empirical calibration target, without a distribution-free guarantee on transferred test data.

\section{Experimental Setup}
\subsection{Data and partitions}
The public LEAD small release has 1,749,494 rows from 200 buildings. Excluding nine without observed January enrollment leaves 191 buildings and 36,385 positive annotations. Fig.~\ref{fig:dataset} visualizes daily variation; models operate hourly.

For seeds $\{2027,2028,2029\}$, buildings are permuted into 114/38/39 training/validation/test groups. Training ends September 30, validation uses October, and testing uses November--December. Earlier target histories supply unlabeled context; test labels never fit preprocessing, models, or thresholds. Table~\ref{tab:splits} gives sample sizes. This is building/calendar, not site, shift.

% Defer across both column breaks to separate the first three figures.
\afterpage{\afterpage{%
\begin{figure}[t]
\centering
\includegraphics[width=\columnwidth]{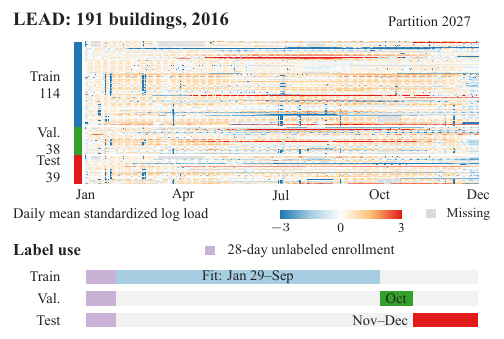}
\caption{Dataset and label-use timeline for partition 2027. Rows are buildings; pixels are daily means of observed enrollment-standardized log load, clipped to $[-3,3]$ for color only. Gray means no observed readings. Colors show load, not anomaly labels; earlier target history remains unlabeled context.}
\label{fig:dataset}
\end{figure}
}}
\begin{table}[t]
\caption{Actual labeled/observed endpoints by partition. Every training fit samples 300,000 readings. Prevalence is the percentage of positive annotations.}
\label{tab:splits}
\centering\scriptsize
\begin{tabular*}{\columnwidth}{@{\extracolsep{\fill}}rrrrrr@{}}
\toprule Seed & Train avail. & Val. $n$ & Test $n$ & Val. (\%) & Test (\%)\\\midrule
2027 & 636,913 & 26,066 & 56,271 & 1.83 & 2.12\\
2028 & 635,816 & 26,839 & 56,092 & 1.89 & 1.60\\
2029 & 639,022 & 26,195 & 56,512 & 2.23 & 1.50\\
\bottomrule\end{tabular*}
\end{table}

\subsection{Independent appliance-domain evaluation}
REFIT combines cleaned measurements~\cite{murrayrefitclean} with manual intervals~\cite{rashidrefitannotations}: sure (S) and not-sure (NS) anomalies~\cite{rashid2019refit}. All nine appliance channels in each available home (1, 2, 3, 4, 5, 11) are included, regardless of anomaly occurrence.

Hourly means require at least 225 readings; publisher imputations remain. S-overlapping hours are positive, NS hours are excluded from labels, and unlisted hours are annotation-negative rather than verified fault-free. Timestamps and source checksums are verified.

Each of six folds tests one home, validates on the next, and trains on four. Per-channel enrollment uses the first 672 usable hours of 2014 and is excluded from fitting. Validation is October; testing spans November 2014--June 2015. Features and settings are unchanged and were fixed before prediction. This is separately trained evaluation, not zero-shot transfer.

\subsection{Models and implementation}
Supervised variants share up to 300,000 uniformly sampled endpoints. HGB uses 200 iterations, learning rate 0.08, 31 leaves, minimum leaf size 50, $L_2=1$, and no early stopping. We compare B, B+N, B+W, B+N+W, and B plus lags 1--169. Controls are logistic regression, a 200-tree Isolation Forest trained on at most 100,000 annotation-negative rows, and a LEAD-only temporal convolutional network (TCN) with 170-hour inputs; \NeuralDescription{}

Three exploratory Fu-derived controls~\cite{fu2022trees} use 30 past lags, differences, ratios, current value, and calendar variables (64 features). We test the published 100-tree Light Gradient Boosting Machine (LightGBM) settings, HGB, and their union with B (99 features), omitting future shifts, metadata, target encoding, and retrospective processing.

Classical models use scikit-learn 1.6.1; LightGBM is 4.6.0. Released code retains hashes, splits, predictions, and checks for disjoint roles, unique timestamps, finite features, and future-reading invariance.

\subsection{Metrics and uncertainty}
Primary pointwise AP sums precision weighted by recall increments, rather than trapezoidal area under the precision--recall curve. Secondary measures are area under the receiver operating characteristic curve (ROC-AUC), validation-selected F1, and precision, recall, FPR and false-positive readings per 24 scored readings at the validation-normal threshold. This workload unit is building-days on LEAD and appliance-days on REFIT, not alarm tickets. Macro-building AP excludes single-class buildings; workload retains them.

Observed positive segments are consecutive labeled test hours within a series, split by missing/uncertain hours and truncated at test boundaries. A segment is hit by any original positive prediction; delay is conditional on detection. These are annotation segments, not verified incidents, and point predictions are never expanded to whole events.

LEAD means and standard deviations describe three overlapping partitions. A prespecified first-partition bootstrap resamples test buildings 1,000 times for combined-minus-B AP. REFIT AP/recall use four positive-bearing test homes; validation-optimized F1 is available for only two, while workload uses all six. Fold training sets overlap. Neither these summaries nor post-hoc workload, duration and calibration diagnostics establish independent population replications. All planned outcomes are retained.

\section{Results and Discussion}
\subsection{Ranking and component effects}
Combined features have the highest mean LEAD AP, but the effect is partition-dependent (Table~\ref{tab:ranking}). Combined-minus-B AP is $+0.0628$, $+0.0107$, and $-0.0047$ for seeds 2027--2029 (mean $+0.0230$). For the prespecified first partition, 1,000 paired building bootstraps give a 95\% interval of $[0.0210,0.1004]$; this does not establish a population-wide advantage.

\begin{table}[t]
\caption{Pointwise average precision: mean $\pm$ sample standard deviation. LEAD uses three overlapping partitions; REFIT uses four homes with test positives. Homes 4 and 5 remain in workload evaluation. Last three rows: exploratory causal adaptations, not exact Fu reproductions. Dashes: not evaluated externally.}
\label{tab:ranking}\centering\scriptsize
\begin{tabular*}{\columnwidth}{@{\extracolsep{\fill}}lcc@{}}\toprule Model & LEAD & REFIT\\\midrule
Seasonal trees (B) & 0.607 $\pm$ 0.121 & 0.028 $\pm$ 0.020\\
B + neighborhood & 0.620 $\pm$ 0.123 & 0.027 $\pm$ 0.023\\
B + Haar & 0.625 $\pm$ 0.142 & 0.031 $\pm$ 0.029\\
B + neighborhood + Haar & 0.630 $\pm$ 0.147 & 0.034 $\pm$ 0.035\\
Dense-lag trees & 0.599 $\pm$ 0.112 & 0.029 $\pm$ 0.022\\
Logistic regression & 0.459 $\pm$ 0.099 & 0.004 $\pm$ 0.004\\
Isolation Forest & 0.321 $\pm$ 0.060 & 0.042 $\pm$ 0.041\\
Temporal convolution & 0.529 $\pm$ 0.066 & ---\\
Fu-causal / LightGBM & 0.529 $\pm$ 0.035 & ---\\
Fu-causal / HGB & 0.553 $\pm$ 0.055 & ---\\
B + Fu-causal / HGB & 0.596 $\pm$ 0.091 & ---\\
\bottomrule\end{tabular*}
\end{table}

\begin{figure*}[t]
\centering
\includegraphics[width=\textwidth]{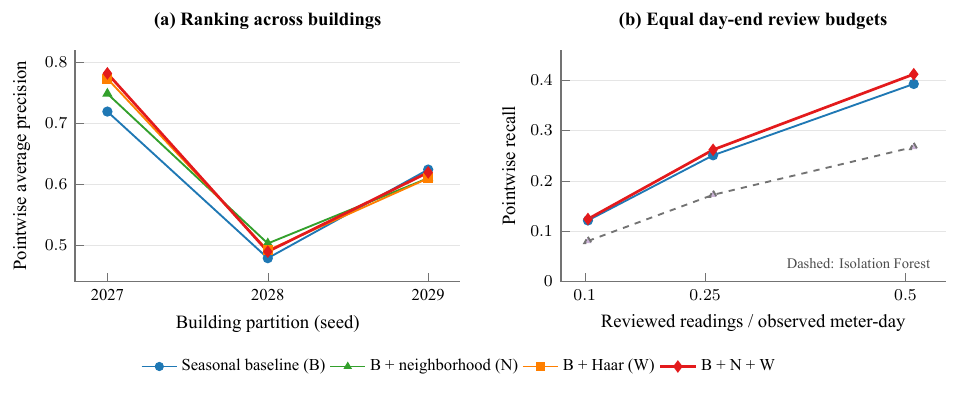}
\caption{Ranking and workload diagnostics. (a) Pointwise AP on each building partition. (b) Exploratory day-end screening at equal review counts within each partition. The horizontal axis reports realized review rates after daily rounding; connecting lines guide the eye. This batching diagnostic is distinct from current-hour threshold alarms. B: seasonal baseline; N: neighborhood; W: Haar.}
\label{fig:results}
\end{figure*}

Mean AP is 0.620 for N, 0.625 for W, 0.630 combined, and 0.599 for dense lags. N leads in partition 2028, while B leads in 2029. Combined macro-building AP is 0.643 versus 0.616 for B, but ROC-AUC is lower (0.899 versus 0.902), showing why one score is insufficient.

Fu-causal controls reach mean AP 0.529 with LightGBM, 0.553 with HGB, and 0.596 when united with B. Combined-minus-union AP is $+0.0877$, $-0.0249$, and $+0.0383$. These exploratory controls are not Fu et al.'s complete system; the single TCN result (0.529) is not a ranking against tuned sequence models.

\subsection{Operating-point tradeoffs}
Ranking gains do not ensure better transferred decisions: combined mean F1 is 0.6275 versus 0.6271 for B, while Haar-only reaches 0.6435.

\begin{figure}[t]
\centering
\includegraphics[width=.82\columnwidth]{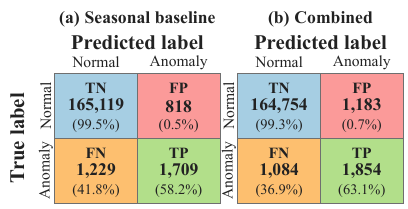}
\caption{Standard binary confusion matrices at validation-normal 99th-percentile thresholds. Rows are true labels and columns are predictions; cells report true-negative (TN), false-positive (FP), false-negative (FN), and true-positive (TP) counts with row-normalized percentages. Overlapping partitions repeat readings, so pooled rates differ from partition means.}
\label{fig:confusion}
\end{figure}

At the validation-normal threshold, combined recall rises from 0.560 to 0.607, but false-positive readings rise from 0.116 to 0.168 per meter-day (Fig.~\ref{fig:confusion}). Test FPR ranges from 0.28\% to 1.33\%; Haar-only has lower mean workload with recall near B. LEAD provides no cost ratio for missed anomalies versus review workload.

Combined event hit rates are 60.2\%, 35.3\%, and 56.3\% over 113, 116, and 126 observed segments. Mean coverage is 50.6\% versus 44.7\% for B; conditional median delays of 0, 0, and 1 hour exclude missed segments.

\subsection{Independent appliance-domain results}
All 54 appliance channels satisfy enrollment availability. Home 2 enrolls February 20--March 20 and home 11 June 3--July 1; the others enroll in January. The six test portfolios contain 264,097 eligible readings and 368 positive annotations (0.139\%) in 33 observed segments. Four homes have test positives, while homes 4 and 5 contribute only to workload. Validation-F1 optimization is evaluable on only two positive-bearing test homes, so it cannot support a broad F1 conclusion.

\begin{figure}[t]
\centering
\includegraphics[width=\columnwidth]{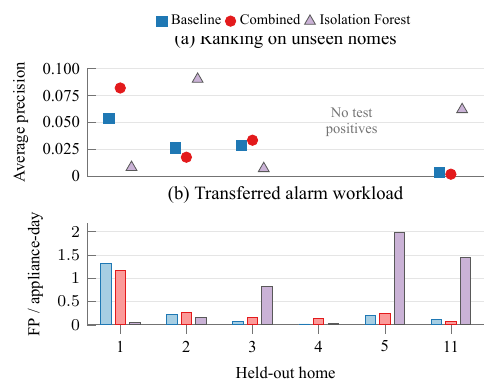}
\caption{Independent REFIT replication with fixed settings. (a) Pointwise AP for homes with annotated test anomalies; homes 4 and 5 have none. (b) False-positive (FP) readings per 24 scored appliance-hours at validation-normal thresholds. Positive hours/segments: home 1, 207/10; 2, 19/2; 3, 127/16; 11, 15/5. Models share source homes across folds.}
\label{fig:refit}
\end{figure}

Combined mean AP is 0.0337 versus 0.0279 for B, a difference of 0.00575, with gains in two of four homes (Fig.~\ref{fig:refit}). Removing home 1 changes the mean paired difference to $-0.00187$; this is descriptive sensitivity, not a population confidence interval. Absolute precision remains limited despite the mean ranking gain. Isolation Forest obtains the highest external mean AP (0.0418), so supervised descriptors do not dominate the tested alternatives.

At transferred validation-normal thresholds, combined macro-home recall is 0.232 versus 0.165 for B over the four positive-bearing homes. The mean of six home-specific false-positive rates per appliance-day rises from 0.326 to 0.338. Isolation Forest reaches macro-home recall 0.444 but incurs 0.749 false-positive readings/day. Its external fit uses a fixed uniform sample of source negatives: an index audit identified and corrected an initial ordered-prefix sampling implementation, with all six initial outcomes retained separately. Weighting matters: pooling the six test portfolios yields B, combined and Isolation Forest true-positive/false-positive counts of 72/3,673, 76/3,785 and 34/8,450, respectively. Thus the higher macro-home recall of Isolation Forest does not mean that it finds more positive readings overall.

\subsection{Equal-review-budget diagnostic}
For each test day, we select the top $K=\min\{n,\lceil qn/24\rceil\}$ scores for $q\in\{0.1,0.25,0.5\}$; ties never use labels. This equal-count diagnostic requires day-end batching and is not a live current-hour policy.

At $q=0.25$ (realized 0.260 LEAD; 0.336 REFIT), combined versus B recall is 0.262 versus 0.251 and 0.191 versus 0.167, respectively. REFIT Isolation Forest reaches 0.244; at $q=0.1$, combined loses to B (0.043 versus 0.084). Fig.~\ref{fig:results}(b) shows LEAD; released results retain all models and folds.

\subsection{Calibration and failure analysis}
Short LEAD segments remain difficult: B detects 56/224 lasting 1--6 hours versus 73/224 for combined features, across overlapping partition instances. In a fixed exploratory recalibration, pooling unlabeled October target scores reduces combined false positives/day from 0.168 to 0.008 but recall from 0.607 to 0.359. Separate per-building percentiles instead produce 0.450 false positives/day and 0.386 recall. Thus recent-history calibration does not automatically resolve threshold transfer; all 18 outcomes are retained.

\subsection{Scope and limitations}
Combined-tree fitting takes 4.1--4.5 s per LEAD partition versus 2.6--2.7 s for B, excluding feature preparation; hardware prevents neural timing comparison. The study establishes neither fault diagnosis nor energy savings. REFIT has a small availability-selected cohort, upstream imputation, imperfect labels, and uncertain annotation timezones. Negative labels are not verified fault-free periods, and neither domain supplies operator costs or establishes deployment reliability.

\section{Conclusion}
Compact past-only descriptors improve mean AP over seasonal trees on LEAD and on an independent REFIT replication, but gains are partition-dependent and do not establish a consistently superior detector. REFIT reverses the macro-AP ranking against a normal-training-only Isolation Forest, and low-budget screening exposes additional failures. At the transferred threshold, Haar contrasts alone gave the highest precision and lowest false-positive workload at baseline recall, so the preferred representation depends on review capacity. Broader validation requires additional homes, reliable incident labels, and operator-defined costs. Future work could add operating context, as in traffic-aware intention prediction~\cite{nia2025traffic}, or multimodal sensing, as in crop phenotyping~\cite{mcfarland2025phenotyping}; these cross-domain precedents are not evidence from the energy data.

\bibliographystyle{IEEEtran}
\bibliography{references}
\end{document}